\makeatletter
\def\input@path{{}}
\makeatother
\documentclass[runningheads]{llncs}

\usepackage{amsmath,amssymb,booktabs,graphicx,multirow}
\usepackage[hidelinks]{hyperref}
\usepackage{url}
\newcommand{\E}{\mathbb{E}}
\newcommand{\Var}{\operatorname{Var}}
\newcommand{\clip}{\operatorname{clip}}
\newcommand{\VAIV}{\textsc{Vaiv}}
\begin{document}
\setlength{\emergencystretch}{4em}

\title{Co-Versioned Audit Inverse Views: Keeping Data and Measurement Semantics in One Snapshot}
\titlerunning{Co-Versioned Audit Inverse Views}
\author{Yusen Wu \and Xiaotie Deng}
\authorrunning{Y. Wu and X. Deng}
\institute{Peking University, Beijing, China}
\maketitle

\begin{abstract}
A historical analytic answer can preserve yesterday's records yet silently reinterpret them with today's measurement model. We call this requirement the \emph{semantic snapshot invariant}: data and the operator giving them meaning must resolve at one system-time cutoff. We instantiate this principle as a \emph{co-versioned audit inverse view} (\VAIV) for latent measurements. Anchors compile measurement semantics into a versioned catalog; typed data and structured catalog changes compile to exact physical deltas, with rebuild as fallback. For any fixed cutoff, replay is deterministic; live histories converge after receiving the same revisions. Across 2,400 controlled orders, \VAIV has zero violations and maximum discrepancy $2.22\times10^{-16}$. At 64 coordinates, validated-catalog numerical migration kernels are $19.42\times$ and $2.58\times$ faster than rebuild for parameter and rank-one changes. Stress tests remain certified through condition number $10^7$; at $10^9$ the certificate rejects explicit-inverse service while Cholesky remains accurate. An injected lifecycle over BPI Challenge 2018 values verifies all evidence transitions without presenting injected revisions as source events.
\end{abstract}

\section{Introduction}

Organizations routinely ask historical questions whose answers are not stored columns. A manufacturer, for example, approves a rebate but later estimates what fraction reached the promised activity from noisy outcome, settlement, and voucher records. A small audited subset fixes the latent scale. Both the records and the measurement contract learned from those anchors continue to change.

This creates a semantic form of temporal inconsistency. An as-of query may recover exactly the evidence known at time $t$ but evaluate it with a catalog learned later. The records are historically correct while the answer is not: a loading, covariance, or even the scale of the latent quantity has been imported from the future. Conversely, merely versioning the catalog does not say how it and the evidence must be bound or how the resulting analytic state should be maintained.

Our high-level principle is \emph{co-versioned analytic semantics}: an analytic snapshot is the evaluation of data and interpretation logic resolved at one common system-time cutoff. The semantic snapshot invariant turns this principle into four obligations: \emph{same-cutoff binding} of both logs, \emph{supported interpretation} by a declared operator, \emph{typed evolution} that distinguishes data deltas from semantic migration, and \emph{certified materialization} of the canonical answer. \VAIV realizes this obligation through anchor identification of the latent scale. Replay determinism and numerical certification follow from these obligations rather than forming independent features.

\VAIV is the concrete realization for latent audit measurement. Audited anchors \emph{compile} the interpretation logic: without them, an unknown response and an unknown latent fraction are scale-confounded, so there is no well-defined operator to version. Once compiled, evidence insertion, correction, withdrawal, and restoration become typed changes to the semantic snapshot; catalog replacement becomes semantic migration rather than another numeric delta. Thus identification, temporal resolution, and inverse maintenance are different obligations of one object, rather than a pipeline assembled from statistical and database modules.

Our contributions are:
\begin{enumerate}
\item We define the four obligations of a semantic snapshot and show a \emph{semantic mismatch}: whenever two catalog versions denote different query functions, some admissible evidence is answered differently, so data-only time travel cannot by itself guarantee a historical analytic answer.
\item We realize the contract as \VAIV. A joint resolver binds catalog and evidence; evidence deltas, structured semantic migration, and canonical rebuild maintain one latent query.
\item We prove algebraically exact state fidelity and fixed-cutoff replay determinism, while distinguishing it from terminal convergence across live histories. A finite-precision certificate turns exact-arithmetic fidelity into an executable accept--rebuild--require-factorization policy.
\item We validate the complete contract: revision and catalog isolation, transactional SQLite execution, dynamic-Cholesky comparison, conditioning stress, controlled identification, and a transparent public-data lifecycle.
\end{enumerate}

\begin{figure}[t]
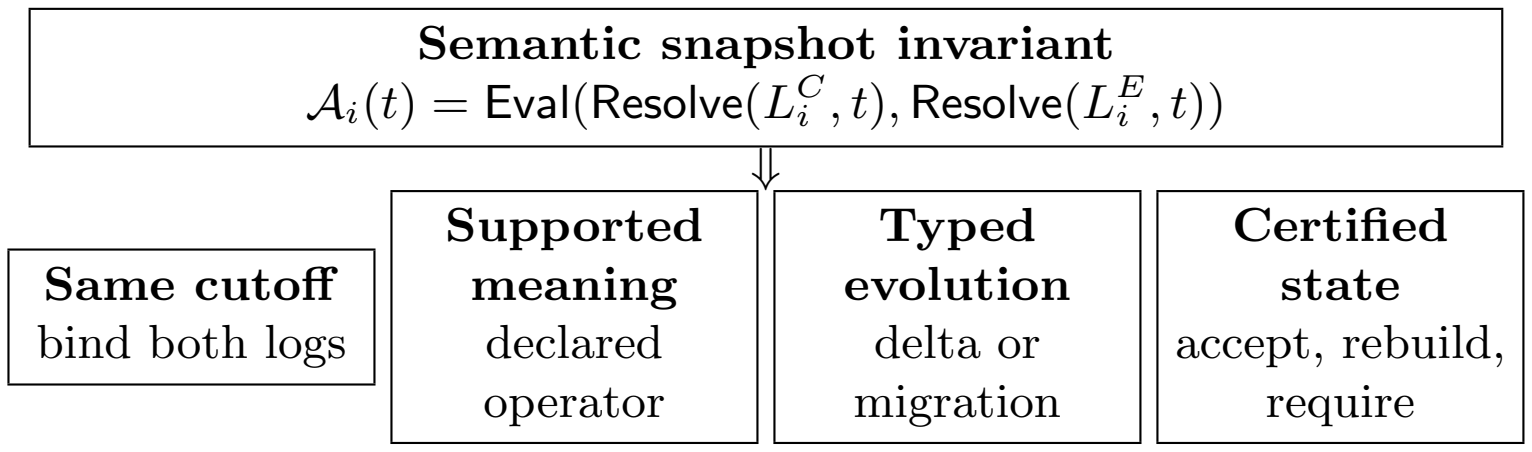

\centering\small
\fbox{\parbox[c]{.78\textwidth}{\centering
\textbf{Semantic snapshot invariant}\quad
$\mathcal A_i(t)=\mathsf{Eval}(\mathsf{Resolve}(L_i^C,t),\mathsf{Resolve}(L_i^E,t))$}}
\\[-1pt] $\Downarrow$ \\[-1pt]
\begin{tabular}{@{}cccc@{}}
\fbox{\parbox[c]{.18\textwidth}{\centering\textbf{Same cutoff}\\bind both logs}}
&\fbox{\parbox[c]{.18\textwidth}{\centering\textbf{Supported meaning}\\declared operator}}
&\fbox{\parbox[c]{.18\textwidth}{\centering\textbf{Typed evolution}\\delta or migration}}
&\fbox{\parbox[c]{.18\textwidth}{\centering\textbf{Certified state}\\accept, rebuild, require}}
\end{tabular}
\caption{One invariant induces four obligations; \VAIV is their latent-audit realization, not a linear pipeline of independent modules.}
\label{fig:overview}
\end{figure}

\section{Related Work}

Incremental view maintenance replaces repeated query evaluation by delta propagation; higher-order techniques extend this idea to frequently changing views \cite{GuptaMumick1995,DBToaster2014}. LINVIEW derives incremental programs for linear-algebra expressions \cite{NikolicEtAl2014LINVIEW}; F-IVM maintains relational analytics, including covariance sufficient statistics, with factorized ring payloads \cite{KaraEtAl2024FIVM}. Dynamic Cholesky bordering and deletion provide a factorized alternative to explicit inverse maintenance. These techniques supply physical operators after a query and active interpretation have been selected. \VAIV adds the preceding semantic decision: which version of learned interpretation logic belongs to an evidence snapshot. Upstream joins can therefore use F-IVM, while a certified service path can use Cholesky.

Temporal databases distinguish valid time and transaction time \cite{DyresonEtAl1994Temporal}. Our view supports system-time as-of queries rather than general valid-time interval queries. Event time identifies the business occurrence, source-observation time orders revisions, and system-ingestion time determines what the database knew. Provenance systems retain where values came from \cite{BunemanEtAl2001Provenance}, while uncertain-data systems avoid silently materializing one unsupported truth \cite{Widom2005Trio}. Revision rank determines dominance and lineage must change across corrections. Status is part of query semantics, so an observed zero differs from a withdrawn or invalid value.

Production ML platforms such as TFX track pipeline artifacts and continuously refresh models as data change \cite{BaylorEtAl2017TFX}; ModelHub provides model lifecycle management, lineage, and storage for versioned learned artifacts \cite{MiaoEtAl2017ModelHub}. These systems establish model and data provenance as first-class operational concerns. \VAIV shifts the managed object from a training artifact or model-history query to a database as-of answer: the catalog and evidence share a cutoff, their revisions have query semantics, and the materialization is certified against their joint canonical evaluation. A registry can store $L^C$; the semantic snapshot contract determines how its selected version participates in the query.

Per-channel revision dominance is a max-register join and inherits the commutative, associative, and idempotent convergence pattern of state-based conflict-free replicated data types (CRDTs) \cite{ShapiroEtAl2011CRDT}. \VAIV couples this register state to exact bidirectional matrix deltas and distinguishes deterministic replay of fixed system timestamps from terminal convergence across different live arrival histories.

Data-quality systems validate schemas and evolving data \cite{SchelterEtAl2018Deequ,BreckEtAl2019TFDV,SinthongEtAl2022DQDF}. Audit analytics emphasizes population monitoring and traceable exceptions \cite{AppelbaumKoganVasarhelyi2017,HuangNoVasarhelyiYan2022,VasarhelyiAllesKogan2004}. Those lines determine whether evidence is admissible; our question is how an admissible revision changes an identified latent answer without recomputing it from scratch.

Generalized least squares and Schur complements provide the numerical foundation, while proxy and causal methods study identification from indirect measurements \cite{ChernozhukovEtAl2018,KivvaEtAl2023CrossMoment,SverdrupCui2023Proximal}. Our contribution is the query contract that unifies these mechanisms with registries, temporal resolution, and IVM: its four obligations fix version selection, supported meaning, revision behavior, and physical fidelity for a historically auditable answer.

\section{Problem and Data Model}

\subsection{Semantic snapshot invariant}

Let $\mathsf{Resolve}(L,t)$ return the revision-dominant state of a log at system-time cutoff $t$. For unit $i$, define the canonical analytic snapshot
\begin{equation}
\mathcal A_i(t)=\mathsf{Eval}\bigl(\mathsf{Resolve}(L_i^C,t),
                                  \mathsf{Resolve}(L_i^E,t)\bigr),
\label{eq:semantic-snapshot}
\end{equation}
where $L_i^C$ contains interpretation-logic revisions and $L_i^E$ contains evidence revisions. The invariant is operational only when all four obligations hold. \emph{Same-cutoff binding} gives co-temporal closure. \emph{Supported interpretation} requires the selected catalog to denote a declared query, rather than an untracked function. In the \VAIV realization, anchor identification makes that query meaningful on the latent scale. \emph{Typed evolution} assigns every dominant revision either a data delta or semantic migration. \emph{Certified materialization} requires physical state to equal $\mathcal A_i(t)$ within the declared numerical policy. Respectively, these obligations prevent future-model leakage, unsupported versions, stale transition logic, and corrupted numerical state.

\begin{proposition}[Semantic mismatch]
Let two catalog versions $C_a$ and $C_b$ induce non-identical query functions $Q_{C_a}$ and $Q_{C_b}$ on their common admissible evidence domain. Then some evidence state $D$ satisfies $Q_{C_a}(D)\ne Q_{C_b}(D)$. Consequently, resolving historical $D$ but applying $C_b$ when only $C_a$ was visible violates co-temporal closure.
\end{proposition}

The result follows directly from non-identity of the functions, but exposes the missing database obligation: preserving the rows alone is insufficient whenever interpretation logic changes. For Eq.~\eqref{eq:query}, revisions to supported $H$, $G$, or $\Omega$ generically change that function. The proposition does not require every catalog revision to change every answer; it establishes why catalog time is part of query semantics rather than metadata.

\subsection{Audit query}

For unit $i$, let $q_i\in[0,1]$ be an unobserved execution or transmission fraction. Evidence channel $j$ follows an affine measurement contract
\begin{equation}
z_{ij}=h_{ij}+g_{ij}q_i+\eta_{ij},\qquad
\Var(\eta_{i,S}\mid q_i)=\Omega_{i,S}
\label{eq:measurement}
\end{equation}
for any active channel subset $S$. The system-versioned measurement catalog $C_i=(H_i,G_i,\Omega_i)$ is fixed only within an evidence fast path; a loading, intercept, channel-set, or covariance revision selects new semantics and a compatible migration plan.

The query is
\begin{equation}
Q(i,t)=\frac{G_{i,S_t}^{\top}\Omega_{i,S_t}^{-1}(Z_{i,S_t}-H_{i,S_t})}
{G_{i,S_t}^{\top}\Omega_{i,S_t}^{-1}G_{i,S_t}},
\label{eq:query}
\end{equation}
where both $C_i(t)$ and the evidence pair $(S_t,Z_{i,S_t})$ are those visible at snapshot $t$. We retain the unprojected result in the view and apply $\clip_{[0,1]}$ only when the audit application requires a bounded report. This keeps maintenance algebra exact.

\subsection{Jointly versioned catalog and evidence}

A catalog event has key $(\textit{unit},\textit{catalog-rank})$ and carries system-ingestion time, lineage, ordered channels, $H$, $G$, and positive-definite $\Omega$. Its as-of resolver is
\begin{equation}
c_i^*(t)=\max\{r:t_x^C(i,r)\leq t\},\qquad C_i(t)=C_{i,c_i^*(t)}.
\label{eq:catalog-resolver}
\end{equation}
No answer is supported before a catalog is visible. A dominant catalog revision is not a value correction: it atomically recompiles visible evidence under the newly selected operator. Thus an as-of answer never combines today's fitted catalog with yesterday's evidence unless that catalog was already system-visible yesterday.

Each evidence event has key
\[(\textit{unit},\textit{channel},\textit{revision-rank})\]
and attributes $(t_e,t_o,t_x,s,z,\ell)$: event time, source-observation time, system-ingestion time, status, optional value, and derivation lineage. Status is either \textsf{observed} with a finite typed value or \textsf{withdrawn} without one. Revisions of one logical coordinate preserve $t_e$, strictly increase both rank and $t_o$, and change lineage. The ingestion layer records immutable $t_x$; it need not follow rank because delivery may be out of order. Duplicate delivery of an identical key and payload is idempotent; a conflicting payload is rejected.

For cutoff $t$, the snapshot resolver chooses, independently for every channel,
\begin{equation}
r^*_{ij}(t)=\max\{r: t_x(i,j,r)\leq t\}.
\label{eq:resolver}
\end{equation}
The coordinate is active precisely when its dominant revision is observed and its channel belongs to $C_i(t)$. Thus withdrawal is not a negative value and restoration is a later observed revision, not mutation of history. The logical snapshot $D_i(t)=(C_i(t),S_t,Z_{i,S_t})$ is a deterministic function of catalog and evidence events ingested by $t$. A late evidence or catalog revision can change the current answer but cannot rewrite what the database knew at an earlier cutoff.

\section{Compiling Measurement Semantics from Anchors}

The inverse view requires an identified catalog. The audit application supplies this through anchors, a small set of units for which $q$ is independently adjudicated.

Let $R_i$ indicate an independently adjudicated anchor, $F_i$ be approved value, $W_i$ context, and $V_i$ a downstream outcome. In the response model below, $m(W)$ is the baseline response, $e(W)$ centers approved value, $\theta(W)$ is its response loading, and $\varepsilon$ is a mean-zero residual:
\begin{equation}
V_i=m(W_i)+\theta(W_i)\{q_iF_i-e(W_i)\}+\varepsilon_i.
\label{eq:response}
\end{equation}

\begin{proposition}[Scale non-identification]
From $(F,W,V)$ without audited $q$, the response $\theta$ and transmission $q$ are generally not separately identified: for admissible $c>0$, $(\theta,q)$ and $(c\theta,q/c)$ yield the same product.
\end{proposition}

The identification contract has four parts. \emph{Anchor overlap} requires $0<\Pr(R=1\mid W=w)$ on target support. \emph{Response exogeneity and variation} require $\E[\varepsilon\mid W,qF,R=1]=0$ and $\Var(qF\mid W,R=1)>0$. \emph{Measurement exogeneity} requires $\E[\eta_j\mid W,q,R=1]=0$, finite second moments, conditional variation in $q$, and positive-definite residual covariance. Finally, \emph{catalog transport} equates the conditional response and measurement moments $(\theta,H,G,\Omega)$ learned on anchors with those governing target units on overlapping support. Together these conditions define the support of the linear catalog; audit-selection behavior outside that support remains outside the query domain.

\begin{proposition}[Anchor identification]
Under anchor overlap, response exogeneity and variation, measurement exogeneity, and catalog transport, $\theta(W)$ is identified by the conditional regression moment of Eq.~\eqref{eq:response}; each supported $(h_j,g_j)$ and residual cross-moment is identified by the corresponding anchor regression. Consequently $C_i(t)$ and Eq.~\eqref{eq:query} are identified on overlapping target support.
\end{proposition}

In implementation, customer-group cross-fitting prevents the same group from fitting and evaluating its contract. The outcome becomes another affine coordinate after response normalization. Anchors therefore fix the scale of the query that the database materializes; failure of any stated condition invalidates catalog transport rather than the maintenance algebra.

For fixed, correctly identified $C_i$ and active subspace $S$, Eq.~\eqref{eq:query} is the best linear unbiased inverse with conditional variance $I_S^{-1}$, where $I_S=G_S^\top\Omega_S^{-1}G_S$. Measurement noise separates the estimate from an individual realized $q_i$. We therefore evaluate database fidelity by exact maintenance of the declared query and catalog adequacy by empirical error.

\section{Realizing the Invariant as an Audit Inverse View}

\subsection{Physical state}

For active coordinates $S$, \VAIV stores
\begin{equation}
\mathcal V_S=(S,Z_S,H_S,G_S,\Omega_S,P_S,w_S,N_S,I_S),
\end{equation}
where $P_S=\Omega_S^{-1}$, $w_S=P_SG_S$, $N_S=w_S^\top(Z_S-H_S)$, and $I_S=G_S^\top w_S$. The reported answer is $Q_S=N_S/I_S$. Storing $w_S$ turns a value-only correction into a scalar delta rather than a matrix-vector operation.

\subsection{Two transition classes from one invariant}

The semantic snapshot determines the transition type before it determines the numerical routine. An evidence revision changes resolved data under a fixed interpretation and admits a local delta. A catalog revision changes the interpretation itself and requires semantic migration. The operations below are therefore consequences of which argument of Eq.~\eqref{eq:semantic-snapshot} changed, not independently selected modules.

\paragraph{Forward Schur: insert or restore.}
Let an incoming coordinate have covariance vector $c$ with the active state and variance $\omega$. Define $a=P_Sc$ and conditional variance $v=\omega-c^\top a$. If $v\leq0$, the event cannot form a positive-definite view and is rejected. Otherwise
\begin{equation}
P_{S+j}=\begin{bmatrix}P_S+aa^\top/v & -a/v\\-a^\top/v & 1/v\end{bmatrix}.
\label{eq:forward}
\end{equation}
The remaining state is derived from the enlarged vectors. The update costs $O(|S|^2)$ time and space dominated by the rank-one block update, rather than $O(|S|^3)$ inversion.

\paragraph{Correct.}
A value-only correction $z_k\leftarrow z_k+\delta$ preserves $P,w,$ and $I$. It changes only
\begin{equation}
N\leftarrow N+w_k\delta,\qquad Q\leftarrow N/I,
\label{eq:correct}
\end{equation}
The sufficient-statistic delta is $O(1)$ once the coordinate is located. Our immutable Python reference state additionally copies the $|S|$-entry value vector; an in-place engine can apply the displayed delta directly.

\paragraph{Withdraw.}
Permute the withdrawn coordinate $k$ last and partition the current precision as $P=\left[\begin{smallmatrix}A&b\\b^\top&d\end{smallmatrix}\right]$. The precision of the remaining covariance principal submatrix is
\begin{equation}
P_{S-k}=A-bb^\top/d.
\label{eq:reverse}
\end{equation}
We then recompute $w,N,I$ over the remaining vectors in $O(|S|^2)$. Withdrawing the last coordinate yields an explicit unsupported state rather than division by zero.

\paragraph{Structured semantic migration.}
A catalog change is compiled by its declared structure. For a \emph{parameter migration} with unchanged channels and $\Omega$, reuse $P$ and recompute $w'=PG'$, $I'=G'^{\top}w'$, and $N'=w'^{\top}(Z-H')$ in $O(|S|^2)$. For a \emph{positive low-rank covariance migration} $\Omega'=\Omega+UCU^\top$, where $C\succ0$ has rank $r$, Woodbury gives
\begin{equation}
P'=P-PU(C^{-1}+U^\top PU)^{-1}U^\top P,
\label{eq:catalog-woodbury}
\end{equation}
in $O(|S|^2r+r^3)$ after catalog validation. The declared factors must exactly reproduce the target catalog. Channel changes, undeclared covariance changes, and arbitrary catalog replacement use the canonical $O(|S|^3)$ rebuild. Thus one semantic rule has multiple exact physical plans, with rebuild as the correctness fallback.

\subsection{State fidelity and temporal guarantees}

\begin{theorem}[Event-wise batch equivalence]
Assume every visible catalog covariance is positive definite and each active view has positive information. In exact arithmetic, after any legal evidence transition or dominant catalog replacement, the selected catalog rank and maintained $(P,w,N,I,Q)$ equal those obtained by resolving the same logical snapshot and evaluating Eq.~\eqref{eq:query} by batch inversion. Maintenance is therefore algebraically exact relative to the declared view.
\end{theorem}

\emph{Proof sketch.} Equations~\eqref{eq:forward} and \eqref{eq:reverse} are block-inverse identities; Eq.~\eqref{eq:correct} follows from changing one entry of $Z$. Parameter migration preserves $P$; Eq.~\eqref{eq:catalog-woodbury} is the inverse of the declared covariance update. General migration evaluates the definition directly. Recomputing sufficient statistics establishes the invariant. $\square$

\begin{theorem}[Logged replay and live terminal convergence]
Let $\mathcal L^E$ and $\mathcal L^C$ be finite valid evidence and catalog logs whose events carry immutable system-ingestion times. For any fixed cutoff $t$, processing any permutation of $\mathcal L^E\cup\mathcal L^C$, with arbitrary exact duplicates, yields the same state as batch evaluation on $D_i(t)$. Separately, let two live histories contain the same payloads but assign different ingestion times. At any $T$ after all payloads have arrived in both histories, their terminal states agree; their intermediate known-at snapshots may differ.
\end{theorem}

\emph{Proof sketch.} For a fixed log and cutoff, eligibility $t_x\leq t$ is fixed. Both the catalog register and each evidence register use set union followed by maximum visible rank, a commutative, associative, and idempotent resolution. Their product therefore resolves the same $D_i(t)$ under every processing order; event-wise batch equivalence maps it to one physical answer. Across live histories, ingestion times may change intermediate eligible sets. Once $T$ exceeds every assigned ingestion time, both contain the same payloads and revision maxima, so only the terminal states converge. $\square$

An immediate corollary is known-at snapshot isolation within one log: adding an event whose immutable system-ingestion time is after $t$ cannot change $Q(i,t)$. Each historical query independently binds and compiles both logs at its requested cutoff. Replay invariance covers corrections, removals, restorations, duplicates, and stale revisions within a fixed log; terminal convergence addresses live systems after they have received the same payloads.

\subsection{Finite-precision fidelity certificate}

Floating-point service requires an executable counterpart to algebraic exactness. Let $I_d$ denote the identity matrix of the active dimension. The certificate checks inverse residuals $\|\Omega P-I_d\|_\infty$ and $\|P\Omega-I_d\|_\infty$, precision symmetry, consistency of $(w,N,I,Q)$ with the stored vectors, positive minimum eigenvalue, and covariance condition number. Residual tolerance $10^{-8}$ and symmetry tolerance $10^{-10}$ test backward fidelity to the stored catalog. A failed residual or statistic check triggers canonical rebuild. The fixed representation limit $\kappa_2(\Omega)>10^8$ produces a \emph{factorization required} routing outcome; lower-condition states are either \emph{certified} or \emph{rebuild required}. The stress grid at $10^7$ and $10^9$ evaluates behavior around this declared boundary.

\subsection{Transactional realization}

Our SQLite implementation stores catalog, evidence, and materialized-view relations. Evidence appends apply one transition. A catalog append resolves Eq.~\eqref{eq:catalog-resolver}, selects a structured migration when its preconditions hold, otherwise recompiles visible evidence, and atomically swaps state. Historical queries bind both logs to their cutoff. Invalid revisions roll back without changing materialization.

\section{Experimental Design}

The evaluation follows the invariant rather than individual components. \textbf{RQ1 (co-temporal closure):} Are catalog and evidence cutoffs isolated under revision? \textbf{RQ2 (logical fidelity):} Does every transition and fixed-log replay equal the canonical semantic snapshot? \textbf{RQ3 (physical fidelity):} When is inverse maintenance faster and numerically certifiable, and when must the representation require factorized service? \textbf{RQ4 (compiled meaning):} Do anchors produce a useful latent operator, including on heterogeneous public-derived values?

\subsection{Controlled revision stream}

We generate 100 units with an outcome coordinate and a versioned settlement coordinate. Each settlement is inserted, corrected, withdrawn, and restored; the outcome is already active. For every unit we process all 24 replay permutations of the four fixed revisions. After each of 400 effective operations, we compare channels, precision, numerator, information, and estimate with a fresh batch query at tolerance $10^{-10}$. We then append a later catalog revision that changes one loading: all 100 current states must equal rebuild, while the earlier as-of answers must remain unchanged.

To isolate numerical cost, we generate positive-definite catalogs with 8, 32, and 64 coordinates. Over 50 repetitions we compare evidence transitions with batch inversion and dynamic Cholesky, and compare validated-catalog numerical migration kernels with rebuild. All methods receive identical arrays and match the same batch answer. These kernel measurements begin after catalog validation; the separate SQLite study includes validation, logging, and transaction costs.

We separately test long-sequence finite-precision fidelity at dimensions 8 and 32, target condition numbers $10$, $10^3$, $10^5$, $10^7$, and $10^9$, and 1, 100, and 1,000 withdraw--restore cycles. Every checkpoint compares the explicit inverse and dynamic Cholesky answers with an independent batch solve, applies the certificate, and records rebuild or factorization requirement. This grid tests the boundary of the physical representation rather than assuming exact-arithmetic identities guarantee numerical service.

The end-to-end SQLite study scales from 100 to 10,000 units (500 to 50,000 revision events). At each scale it measures transactional update throughput, 100 sampled materialized-current and canonical historical queries, database size, and restart recovery. It checks rollback and exact recovery after restart. A separate 16-coordinate stream scales to 100,000 corrections and compares the cached value delta with a batch linear solve, avoiding explicit inversion as the only baseline. Historical query latency remains dominated by log compilation in the prototype; current-query materialization is the optimized path.

\subsection{Controlled latent measurement}

The identification study uses three enterprise-format controlled populations with customer-disjoint train, validation, and test groups. Five seeds and anchor fractions 5\%, 10\%, and 20\% yield 45 unique contract fits. Same-anchor linear, random-forest (RF), and histogram-gradient-boosted estimators receive the same context, outcome signal, typed documentary values, and missingness indicators. This comparison separates the benefit of an interpretable identified inverse from predictive superiority.

Generator interventions replace the fitted response, documentary operator, and covariance in turn. An observed-zero versus missing-as-zero intervention tests whether typed state affects the declared inverse. These experiments address the substantive meaning of the query, complementing the exact engine checks in RQ1 and RQ2.

\subsection{BPI Challenge 2018 analogue}

BPI Challenge 2018 contains 43,809 agricultural-payment applications and 2,514,266 events \cite{VanDongenBorchert2018BPIC}. We form 43,697 positive-amount application-year units with a payment decision. Application, activity, document, and organization views use only events strictly before the first payment decision. Payment, penalty, rejection, inspection-result, year, and selection fields are excluded from view fitting.

We fit measurement coordinates on 2015 anchors and evaluate 2016, fit 2016 and evaluate 2017, and pool 2015--2016 for 2017. Target-year payment ratios are evaluation-only: perturbing them must leave every maintained prediction unchanged. Across the three environments, we first replay all 24 orders of four logged pre-decision views for 128 target units each. We then apply an explicitly \emph{injected lifecycle} to the document coordinate: a quantized initial value, correction to its authentic pre-decision value, validation withdrawal, and restoration. This stress workload combines public-derived values with controlled revision semantics. Every effective state is checked against batch evaluation, and all 24 lifecycle orders must terminate at the authentic public-derived view.

\section{Results}

\subsection{Exact mutable maintenance}

\begin{table}[t]
\centering\small
\caption{Replay invariance and batch equivalence. ``Orders'' counts complete processing permutations of a fixed log; violations count distinct terminal states beyond one.}
\label{tab:correctness}
\begin{tabular}{lrrrrr}
\toprule
Workload & Units & Events & Orders & Max. state $|\Delta|$ & Viol.\\
\midrule
Controlled revision stream & 100 & 400 & 2,400 & $2.22\times10^{-16}$ & 0\\
BPI pre-decision views & 384 & 1,536 & 9,216 & $5.82\times10^{-14}$ & 0\\
BPI injected lifecycle & 384 & 1,536 & 9,216 & $3.64\times10^{-12}$ & 0\\
\bottomrule
\end{tabular}
\end{table}

Table~\ref{tab:correctness} answers RQ1 and RQ2. Every controlled state after insert, correction, withdrawal, and restoration matches a fresh batch inverse. All 2,400 fixed-log replay permutations collapse to one terminal answer per unit; the maximum discrepancy is $2.22\times10^{-16}$. Snapshot queries before the withdrawal retain the corrected value, snapshots between withdrawal and restoration contain only the outcome coordinate, and later snapshots contain the restored value. Exact duplicate replay is a no-op, while all injected lineage and unit faults are rejected transactionally. A correction with an old source-observation time but later system-ingestion time changes the current view without changing an earlier known-at query.

The append-only BPI analogue checks 9,216 complete paths over 384 target units. Its maximum estimate discrepancy is $5.82\times10^{-14}$ and it has no terminal disagreement. The injected lifecycle adds 1,536 states spanning insertion, correction, withdrawal, and restoration, plus another 9,216 fixed-log orders. Its maximum state discrepancy is $3.64\times10^{-12}$, and every terminal answer recovers the authentic pre-decision value. Perturbing target-year labels leaves both experiments unchanged. This strengthens lifecycle coverage on heterogeneous public-derived values while retaining an explicit boundary between observed and injected revisions.

\subsection{Update and query cost}

\begin{table}[t]
\centering\small
\caption{Median evidence-update or validated-catalog numerical-kernel latency ($\mu$s); ``--'' is inapplicable.}
\label{tab:latency}
\begin{tabular}{rrr r r}
\toprule
$|S|$ & Operation & \VAIV & Dyn. Chol. & Batch\\
\midrule
8 & correct & 9.9 & \textbf{8.0} & 122.6\\
8 & withdraw & \textbf{109.2} & 156.6 & 149.9\\
8 & restore & 105.7 & \textbf{103.5} & 124.4\\
32 & correct & 11.4 & \textbf{9.1} & 244.0\\
32 & withdraw & \textbf{159.1} & 412.0 & 338.3\\
32 & restore & 129.6 & \textbf{122.4} & 247.3\\
64 & correct & 13.1 & \textbf{10.2} & 584.8\\
64 & withdraw & \textbf{248.5} & 774.3 & 669.4\\
64 & restore & 154.0 & \textbf{148.1} & 591.2\\
64 & catalog $H,G$ & \textbf{34.2} & -- & 663.5\\
64 & catalog rank-1 & \textbf{255.7} & -- & 659.3\\
\bottomrule
\end{tabular}
\end{table}

Table~\ref{tab:latency} answers RQ3 at the numerical-kernel boundary. Dynamic Cholesky is faster for correction and within $4\%$ for restoration; reverse Schur is $3.12\times$ faster for withdrawal here. At 64 coordinates, parameter and positive rank-one covariance migration kernels are $19.42\times$ and $2.58\times$ faster than rebuild and batch-equivalent. The separate system study supplies the end-to-end catalog-append measurements.

\begin{table}[t]
\centering\small
\caption{Long-sequence numerical fidelity through 1,000 withdraw--restore cycles. Errors are maxima against an independent batch solve over both tested dimensions.}
\label{tab:stability}
\begin{tabular}{lrrl}
\toprule
Target condition & \VAIV{} $|\Delta|$ & Chol. $|\Delta|$ & Certificate outcome\\
\midrule
$10$--$10^7$ & $1.34\times10^{-13}$ & $7.70\times10^{-14}$ & certified / rebuild\\
$10^9$ & $1.12\times10^{-3}$ & $8.84\times10^{-11}$ & factorization required\\
\bottomrule
\end{tabular}
\end{table}

Table~\ref{tab:stability} completes RQ3. All 24 checkpoints through condition $10^7$ are certified, with at most three canonical rebuilds and maximum inverse residual $7.55\times10^{-9}$. At condition $10^9$, the explicit inverse error grows with repeated downdates, so all six checkpoints issue \textsf{factorization\_required}; the separately maintained Cholesky comparator has maximum error $8.84\times10^{-11}$. This establishes the observed boundary at which the certificate routes service to a factorized representation.

\begin{table}[t]
\centering\small
\caption{End-to-end SQLite scale. Update rate includes catalog registration and five committed events per unit; latencies are medians in microseconds.}
\label{tab:system-scale}
\begin{tabular}{rrrrrr}
\toprule
Units & Events & Events/s & Current & Historical & DB (MB)\\
\midrule
100 & 500 & 2,051 & 108.2 & 526.5 & 0.25\\
1,000 & 5,000 & 2,016 & 110.3 & 530.7 & 1.99\\
10,000 & 50,000 & 1,941 & 121.7 & 539.5 & 19.57\\
\bottomrule
\end{tabular}
\end{table}

Table~\ref{tab:system-scale} shows current and fixed-length historical lookup as units grow; all answers and restart recoveries match canonical compilation. On a separate 100,000-event correction stream, \VAIV sustains 140,348 events/s versus 40,917 for batch solve ($3.43\times$). Across 100 parameter catalog migrations, every current state matches batch and every earlier as-of answer is unchanged. The measurements characterize the prototype's single-writer execution path.

Historical queries are slower than current lookup because the prototype resolves the relevant revision history on demand. The experiment therefore characterizes transactional executability and scale for the evaluated workload; temporal indexing remains an extension.

\subsection{Value of the maintained latent query}

RQ4 separates query correctness from model adequacy. We report mean absolute error (MAE). On the controlled populations, the anchor-identified inverse has MAE 0.185, while same-anchor direct RF reaches 0.128, a paired gap of 0.057 with interval $[0.051,0.063]$. Replacing the fitted response system and its compatible residual covariance by generator values lowers inverse MAE to 0.148, recovering 0.038 $[0.034,0.041]$ of error. The generator-operator linear inverse reaches 0.146; outcome-only and document-only versions reach 0.285 and 0.180. Multiple evidence sources are complementary, while catalog specification determines predictive accuracy.

Typed state has a measurable consequence. Collapsing missing documents into observed zeros raises generator-operator MAE from 0.146 to 0.167, an increase of 0.021 $[0.019,0.023]$. Direct RF changes little under the same recoding. This is precisely why status belongs in the versioned query: for a structural inverse, withdrawal and zero select different mathematical objects.

These results give a direct deployment rule. Use \VAIV when the organization needs an identified, historically queryable audit quantity and its catalog passes anchor diagnostics; select a direct model when predictive error is the sole objective. The former evaluates the semantics and maintenance of a declared latent query, while the latter targets a prediction endpoint.

\section{Discussion and Limitations}

The semantic snapshot invariant organizes the complete design. Anchor identification compiles what the catalog means; common-cutoff resolution chooses which meaning and evidence coexist; typed deltas or semantic migration preserve the canonical evaluation; and the certificate decides whether the selected physical representation remains faithful. Model registries supply versioned learned artifacts, while the proposed database-query contract binds a supported operator and mutable evidence at one historical cutoff and makes their joint canonical answer the object of maintenance. Registry, temporal, IVM, and factorized-linear-algebra mechanisms then implement the contract's four obligations.

The system compiles same-covariance parameter changes and declared positive low-rank covariance changes into exact structured migrations; Woodbury itself is standard. Full rebuild remains the conservative fallback for arbitrary catalog replacement, channel changes, and indefinite updates. Dynamic Cholesky is faster for some evidence operations, and conditioning may make explicit state uncertifiable. Historical queries compile one unit's prefix on demand, and the prototype is single-writer. Temporal indexes, indefinite structured updates, and multiwriter scheduling remain future work.

The empirical evidence combines complementary roles. Controlled data expose latent truth and catalog revisions; BPI supplies heterogeneous pre-decision values and forward-time separation, with a deliberately injected correction/withdrawal/restoration lifecycle. Field deployment would add independently adjudicated production anchors for testing anchor overlap, measurement exogeneity, catalog transport, and enterprise construct validity. Accordingly, the reported value is an analytic estimate rather than an accounting conclusion.

\section{Conclusion}

We presented co-versioned analytic semantics: historical data and the learned operator that interprets them belong to one semantic snapshot. Its four obligations are same-cutoff binding, supported interpretation, typed evolution, and certified materialization; \VAIV supplies anchor identification for the second obligation in latent audit queries. The resulting query is batch-equivalent after every transition, deterministic for any fixed cutoff, and terminally convergent after common live arrivals. More broadly, mutable analytics should version meaning with data and maintain their joint evaluation---not either artifact alone---as the database object.

\bibliographystyle{splncs04}
\bibliography{references}

\begin{thebibliography}{10}
\providecommand{\url}[1]{\texttt{#1}}
\providecommand{\urlprefix}{URL }
\providecommand{\doi}[1]{https://doi.org/#1}

\bibitem{AppelbaumKoganVasarhelyi2017}
Appelbaum, D., Kogan, A., Vasarhelyi, M.A.: Big data and analytics in the
  modern audit engagement: Research needs. Auditing: A Journal of Practice \&
  Theory  \textbf{36}(4),  1--27 (2017). \doi{10.2308/ajpt-51684}

\bibitem{BaylorEtAl2017TFX}
Baylor, D., Breck, E., Cheng, H.T., Fiedel, N., Foo, C.Y., Haque, Z., Haykal,
  S.E., Ispir, M., Jain, V., Koc, L., Koo, C.Y., Lew, L., Mewald, C., Modi,
  A.N., Polyzotis, N., Ramesh, S., Roy, S., Whang, S.E., Wicke, M., Wilkiewicz,
  J., Zinkevich, M.: {TFX}: A tensorflow-based production-scale machine
  learning platform. In: Proceedings of the 23rd ACM SIGKDD International
  Conference on Knowledge Discovery and Data Mining. pp. 1387--1395 (2017).
  \doi{10.1145/3097983.3098021}

\bibitem{BreckEtAl2019TFDV}
Breck, E., Polyzotis, N., Roy, S., Whang, S.E., Zinkevich, M.: Data validation
  for machine learning. In: Proceedings of the 2nd Conference on Systems and
  Machine Learning (2019)

\bibitem{BunemanEtAl2001Provenance}
Buneman, P., Khanna, S., Tan, W.C.: Why and where: A characterization of data
  provenance. In: Database Theory -- ICDT 2001. Lecture Notes in Computer
  Science, vol.~1973, pp. 316--330. Springer (2001).
  \doi{10.1007/3-540-44503-X_20}

\bibitem{ChernozhukovEtAl2018}
Chernozhukov, V., Chetverikov, D., Demirer, M., Duflo, E., Hansen, C., Newey,
  W., Robins, J.: Double/debiased machine learning for treatment and structural
  parameters. The Econometrics Journal  \textbf{21}(1),  C1--C68 (2018).
  \doi{10.1111/ectj.12097}

\bibitem{VanDongenBorchert2018BPIC}
van Dongen, B., Borchert, F.: {BPI Challenge 2018} (2018).
  \doi{10.4121/uuid:3301445f-95e8-4ff0-98a4-901f1f204972}, cC0; 43,809
  applications and 2,514,266 events

\bibitem{GuptaMumick1995}
Gupta, A., Mumick, I.S.: Maintenance of materialized views: Problems,
  techniques, and applications. IEEE Data Engineering Bulletin  \textbf{18}(2),
   3--18 (1995)

\bibitem{HuangNoVasarhelyiYan2022}
Huang, F., No, W.G., Vasarhelyi, M.A., Yan, Z.: Audit data analytics, machine
  learning, and full population testing. The Journal of Finance and Data
  Science  \textbf{8},  138--144 (2022)

\bibitem{DyresonEtAl1994Temporal}
Jensen, C.S., Dyreson, C.E., et~al.: A consensus glossary of temporal database
  concepts. ACM SIGMOD Record  \textbf{23}(1),  52--64 (1994).
  \doi{10.1145/181550.181560}

\bibitem{KaraEtAl2024FIVM}
Kara, A., Nikolic, M., Olteanu, D., Zhang, H.: {F-IVM}: Analytics over
  relational databases under updates. The VLDB Journal  \textbf{33},  903--929
  (2024). \doi{10.1007/s00778-023-00817-w}

\bibitem{KivvaEtAl2023CrossMoment}
Kivva, B., Salehkaleybar, S., Kiyavash, N.: A cross-moment approach for causal
  effect estimation. In: Advances in Neural Information Processing Systems.
  vol.~36, pp. 9944--9955 (2023)

\bibitem{DBToaster2014}
Koch, C., Ahmad, Y., Kennedy, O., Nikolic, M., N{\"o}tzli, A., Lupei, D.,
  Shaikhha, A.: {DBToaster}: Higher-order delta processing for dynamic,
  frequently fresh views. The VLDB Journal  \textbf{23}(2),  253--278 (2014).
  \doi{10.1007/s00778-013-0348-4}

\bibitem{MiaoEtAl2017ModelHub}
Miao, H., Li, A., Davis, L.S., Deshpande, A.: {ModelHub}: Towards unified data
  and lifecycle management for deep learning. In: Proceedings of the 8th
  Biennial Conference on Innovative Data Systems Research (2017)

\bibitem{NikolicEtAl2014LINVIEW}
Nikolic, M., ElSeidy, M., Koch, C.: {LINVIEW}: Incremental view maintenance for
  complex analytical queries. In: Proceedings of the 2014 ACM SIGMOD
  International Conference on Management of Data. pp. 253--264 (2014).
  \doi{10.1145/2588555.2610519}

\bibitem{SchelterEtAl2018Deequ}
Schelter, S., Lange, D., Schmidt, P., Celikel, M., Biessmann, F., Grafberger,
  A.: Automating large-scale data quality verification. Proceedings of the VLDB
  Endowment  \textbf{11}(12),  1781--1794 (2018).
  \doi{10.14778/3229863.3229867}

\bibitem{ShapiroEtAl2011CRDT}
Shapiro, M., Pregui{\c{c}}a, N., Baquero, C., Zawirski, M.: Conflict-free
  replicated data types. In: Stabilization, Safety, and Security of Distributed
  Systems. Lecture Notes in Computer Science, vol.~6976, pp. 386--400. Springer
  (2011). \doi{10.1007/978-3-642-24550-3_29}

\bibitem{SinthongEtAl2022DQDF}
Sinthong, P., Patel, D., Zhou, N., Shrivastava, S., Iyengar, A., Bhamidipaty,
  A.: {DQDF}: Data-quality-aware dataframes. Proceedings of the VLDB Endowment
  \textbf{15}(4),  949--957 (2022). \doi{10.14778/3503585.3503602}

\bibitem{SverdrupCui2023Proximal}
Sverdrup, E., Cui, Y.: Proximal causal learning of conditional average
  treatment effects. In: Proceedings of the 40th International Conference on
  Machine Learning. Proceedings of Machine Learning Research, vol.~202, pp.
  33285--33298 (2023)

\bibitem{VasarhelyiAllesKogan2004}
Vasarhelyi, M.A., Alles, M.G., Kogan, A.: Principles of analytic monitoring for
  continuous assurance. Journal of Emerging Technologies in Accounting
  \textbf{1}(1),  1--21 (2004)

\bibitem{Widom2005Trio}
Widom, J.: {Trio}: A system for integrated management of data, accuracy, and
  lineage. In: Proceedings of the Second Biennial Conference on Innovative Data
  Systems Research. pp. 262--276 (2005)

\end{thebibliography}

\end{document}


\setlength{\emergencystretch}{4em}

\title{Co-Versioned Audit Inverse Views\\Supplementary Material}
\titlerunning{Co-Versioned Audit Inverse Views: Supplement}
\author{Yusen Wu \and Xiaotie Deng}
\authorrunning{Y. Wu and X. Deng}
\institute{Peking University, Beijing, China}
\maketitle

\begin{abstract}
This document gives complete algebraic arguments and experimental protocols for the accompanying paper. It adds detail but introduces no claim required to understand the paper. The submitted paper remains self-contained.
\end{abstract}

\section{Notation and Canonical Query}

For unit $i$, let $L_i^C$ be an append-only catalog-revision log and $L_i^E$ an append-only evidence-revision log.  At system-time cutoff $t$, the canonical answer is
\begin{equation}
\mathcal A_i(t)=\Eval\!\left(\Resolve(L_i^C,t),\Resolve(L_i^E,t)\right).
\label{eq:snapshot}
\end{equation}
The catalog is $C=(H,G,\Omega)$, where $H,G\in\mathbb R^m$ and $\Omega\in\mathbb R^{m\times m}$ is symmetric positive definite.  The resolved evidence state selects an ordered active subset $S$ and values $Z_S$.  With $P_S=\Omega_S^{-1}$, the declared latent query is
\begin{equation}
Q(C,S,Z)=\frac{G_S^\top P_S(Z_S-H_S)}{G_S^\top P_SG_S}.
\label{eq:query}
\end{equation}
It is supported only when a visible catalog exists, every active channel occurs in that catalog, and $I_S=G_S^\top P_SG_S>0$.

An evidence key is $(i,j,r)$: unit, channel, and revision rank.  Its immutable payload contains event time, source-observation time, system-ingestion time, status, optional value, and lineage.  At cutoff $t$, channel $j$ resolves to the maximum rank among events for which the ingestion time is at most $t$.  Catalogs resolve by the same maximum-rank rule.  An observed revision contributes a coordinate; a withdrawn revision does not.

\section{Why the Catalog Is Part of the Snapshot}

\subsection{Semantic mismatch}

\textbf{Proposition 1.} Let catalog versions $C_a$ and $C_b$ induce non-identical query functions $Q_{C_a}$ and $Q_{C_b}$ on a common admissible evidence domain $\mathcal D$.  Then some $D\in\mathcal D$ satisfies $Q_{C_a}(D)\ne Q_{C_b}(D)$.  If only $C_a$ was visible at cutoff $t$, evaluating correctly resolved historical evidence with $C_b$ violates Eq.~\eqref{eq:snapshot}.

\textit{Proof.} Function inequality means precisely that there is an argument in the common domain on which the two functions differ.  Let that argument be $D$.  Because $C_a$ is the catalog selected by $\Resolve(L^C,t)$, Eq.~\eqref{eq:snapshot} equals $Q_{C_a}(D)$.  Substitution of $C_b$ returns $Q_{C_b}(D)$, which differs by construction.  Hence row-level historical recovery is insufficient whenever interpretation logic denotes a changed function.  A degenerate revision that leaves the function identical is harmless but does not eliminate the version-binding obligation. \hfill$\square$

For Eq.~\eqref{eq:query}, changes to $H$, $G$, or $\Omega$ generically change the affine-rational function of $Z$.  The proposition does not require every catalog revision to alter every individual answer.

\subsection{Scale identification from anchors}

Let $R$ indicate an independently adjudicated anchor, $F$ an approved value, $W$ context, and $V$ a downstream outcome.  The response model is
\begin{equation}
V=m(W)+\theta(W)\{qF-e(W)\}+\varepsilon.
\label{eq:response}
\end{equation}

\textbf{Proposition 2.} Without audited $q$, the response $\theta$ and latent transmission $q$ are generally not separately identified.

\textit{Proof.} For any admissible $c>0$ for which $q/c\in[0,1]$, set $\theta_c=c\theta$ and $q_c=q/c$.  Then $\theta_cq_cF=\theta qF$, so the observable response contribution is unchanged. \hfill$\square$

Assume: (i) anchor overlap $0<\Pr(R=1\mid W=w)$ on target support; (ii) $\E[\varepsilon\mid W,qF,R=1]=0$ and $\Var(qF\mid W,R=1)>0$; (iii) for each supported measurement $X_j=h_j+g_jq+\eta_j$, $\E[\eta_j\mid W,q,R=1]=0$, the conditional variation in $q$ is positive, residual second moments are finite, and the supported residual covariance is positive definite; and (iv) these conditional response and measurement moments transport from anchors to targets on overlapping support.

\textbf{Proposition 3.} Under these assumptions, the response coefficient and supported catalog moments are identified on overlapping target support.

\textit{Proof.} Define $\widetilde D=qF-e(W)$ and $\widetilde V=V-m(W)$.  The conditional normal equation is
\[
\E[(\widetilde V-\theta\widetilde D)\widetilde D\mid W,R=1]
=(\theta_0-\theta)\E[\widetilde D^2\mid W,R=1].
\]
Exogeneity removes the conditional error cross-moment, and positive residual variation makes the solution unique.  For channel $j$, the conditional regression of $X_j$ on $q$ identifies $(h_j,g_j)$; pairwise residual products identify covariance entries for channel pairs jointly represented among anchors.  Overlap makes these moments observable on target support, and transport equates anchor and target moments.  An unsupported target pattern is rejected rather than extrapolated. \hfill$\square$

For a fixed identified catalog, minimizing
\[
J(q)=(Z-H-Gq)^\top\Omega^{-1}(Z-H-Gq)
\]
gives Eq.~\eqref{eq:query}, because $J'(q)=-2G^\top\Omega^{-1}(Z-H-Gq)$ and $J''(q)=2G^\top\Omega^{-1}G>0$.  Substitution of $Z=H+Gq+\eta$ yields conditional unbiasedness before projection and variance $(G^\top\Omega^{-1}G)^{-1}$.

\section{Exact Evidence Transitions}

For active subset $S$, \VAIV stores
\[
\mathcal V_S=(S,Z_S,H_S,G_S,\Omega_S,P_S,w_S,N_S,I_S),
\]
where $P_S=\Omega_S^{-1}$, $w_S=P_SG_S$, $N_S=w_S^\top(Z_S-H_S)$, and $I_S=G_S^\top w_S$.  The answer is $N_S/I_S$.

\subsection{Insertion and restoration}

Append a coordinate with covariance vector $c$ and variance $\omega$:
\[
\Omega_{S+j}=\begin{bmatrix}\Omega_S&c\\c^\top&\omega\end{bmatrix},
\qquad a=P_Sc,\qquad v=\omega-c^\top a.
\]
Positive definiteness is equivalent to $v>0$.  The block inverse identity gives
\begin{equation}
P_{S+j}=\begin{bmatrix}P_S+aa^\top/v&-a/v\\-a^\top/v&1/v\end{bmatrix}.
\label{eq:forward}
\end{equation}
Direct block multiplication verifies that $\Omega_{S+j}P_{S+j}=I$.  Multiplying the enlarged loading vector produces exactly $w_{S+j}=P_{S+j}G_{S+j}$; the maintained inner products therefore equal the batch numerator and information.  The matrix work is $O(|S|^2)$.

\subsection{Value correction}

For $Z'=Z+\delta e_k$ under a fixed catalog and subset,
\[
N'=G^\top P(Z'-H)=N+(PG)_k\delta=N+w_k\delta.
\]
The precision, weight, and information are unchanged, so the algebraic update is constant time after lookup.

\subsection{Withdrawal}

Permute the removed coordinate last and partition the stored precision as
\[
P=\begin{bmatrix}A&b\\b^\top&d\end{bmatrix}.
\]
Solving Eq.~\eqref{eq:forward} in reverse shows that the inverse of the retained covariance block is
\begin{equation}
P_{-j}=A-bb^\top/d.
\label{eq:reverse}
\end{equation}
Indeed, in the forward form $d=1/v$, $b=-a/v$, and $A=P_{-j}+aa^\top/v$, so $A-bb^\top/d=P_{-j}$.  Recomputing $w,N,I$ from this precision produces the canonical batch state.  Restoration is a later observed revision followed by Eq.~\eqref{eq:forward}.

\textbf{Theorem 1 (event-wise state fidelity).} Starting from any canonical state, every accepted dominant evidence insertion, correction, withdrawal, or restoration produces the canonical state for the new resolved snapshot.

\textit{Proof.} The insertion and restoration cases follow from the block inverse identity.  Correction follows from linearity in $Z$.  Withdrawal follows from the reverse block identity.  Stale revisions and exact duplicates leave the resolved logical state unchanged and hence require no physical transition.  Conflicting duplicate payloads and invalid transitions are rejected before commit.  Induction over the accepted event sequence completes the proof. \hfill$\square$

\section{Structured Catalog Migration}

When only $(H,G)$ changes and $\Omega$ is byte-identical, $P$ remains valid.  Define
\[
w'=PG',\qquad I'=G'^\top w',\qquad N'=w'^\top(Z-H').
\]
These are the batch definitions for the new catalog, so the migration is exact and costs $O(|S|^2)$.

For a declared positive low-rank covariance update
\[
\Omega'=\Omega+UCU^\top,\qquad C\succ0,
\]
the Woodbury identity gives
\begin{equation}
P'=P-PU(C^{-1}+U^\top PU)^{-1}U^\top P.
\label{eq:woodbury}
\end{equation}
Because $\Omega\succ0$ and $C\succ0$, $\Omega'\succ0$.  The middle matrix is positive definite and invertible.  Multiplying Eq.~\eqref{eq:woodbury} by $\Omega'$ and expanding cancels the rank-$r$ terms, leaving the identity.  Hence $P'=\Omega'^{-1}$.  Recomputing $w',I',N'$ gives the canonical state.  Forming $PU$, the $r\times r$ middle inverse, and the rank-$r$ correction costs $O(|S|^2r+r^3)$.

The implementation accepts this path only when the declared factors reproduce the target covariance exactly after projection to the active subset.  Channel-set changes, indefinite updates, inconsistent factors, and arbitrary replacements use canonical rebuild.  Thus physical-plan selection cannot change Eq.~\eqref{eq:snapshot}.

\section{Replay and Convergence}

\textbf{Theorem 2 (fixed-cutoff determinism).} For a fixed immutable logged history and cutoff $t$, every processing permutation and any number of exact duplicate deliveries resolve to the same logical snapshot and canonical numerical answer.

\textit{Proof.} For the catalog and each evidence channel, resolution takes the maximum revision rank in the finite set of events whose ingestion time is at most $t$.  Maximum over set union is commutative, associative, and idempotent.  Their product therefore yields one catalog and one state per channel independent of delivery permutation and exact duplication.  By Theorem~1 and the catalog-migration argument, every accepted physical transition equals the batch state of the resolved snapshot.  Consequently every replay ends at Eq.~\eqref{eq:snapshot}. \hfill$\square$

\textbf{Corollary 1 (historical isolation).} An event with ingestion time after $t$ cannot change the answer at $t$ because it is excluded before rank resolution.

\textbf{Corollary 2 (terminal convergence).} Two live histories that have received identical event payloads converge after a cutoff later than every arrival, even if their intermediate answers differed.  This does not assert equality of intermediate known-at snapshots when ingestion times differ.

\section{Finite-Precision Certificate}

Exact algebra does not imply reliable floating-point service.  For the stored state
\[
(\Omega,P,G,Y,w,N,I,Q),\qquad Y=Z-H,
\]
certification checks
\begin{align*}
r_{\rm inv}&=\max\{\|\Omega P-I_d\|_\infty,\|P\Omega-I_d\|_\infty\},\\
r_{\rm sym}&=\|P-P^\top\|_\infty,\\
r_w&=\|w-PG\|_\infty,\\
r_N&=|N-w^\top Y|,\qquad r_I=|I-G^\top w|,\\
r_Q&=|Q-N/I|.
\end{align*}
It additionally checks finiteness, the smallest eigenvalue of the symmetrized precision, and $\kappa_2(\Omega)$.  Residual failure under admissible conditioning triggers a fresh batch rebuild and re-certification.  Conditioning beyond the declared bound returns \textsf{factorization\_required}; repeatedly rebuilding an explicit inverse cannot repair an unsuitable representation.

The independent factorized comparator stores $L$ with $\Omega=LL^\top$.  Insertion solves $L\ell=c$ and appends $\sqrt{\omega-\ell^\top\ell}$.  Deletion removes the corresponding column of $L^\top$ and restores triangular form with adjacent Givens rotations.  Both are $O(|S|^2)$ dynamic operations rather than batch factorization.

\section{Experimental Protocols}

\subsection{Controlled revision and catalog study}

Each controlled unit receives a positive-definite catalog and a typed event sequence containing observation, value correction, withdrawal, and restoration.  The study enumerates all 24 permutations of the four delivered revisions while preserving their immutable ranks and timestamps.  After every accepted event it independently resolves the eligible log prefix, constructs the active submatrix, solves the batch query, and compares all maintained fields.  Separate catalog cases cover same-covariance parameter changes, declared positive rank-one covariance changes, channel-set replacement, historical catalog isolation, restart recovery, duplicate delivery, and transactional rejection of invalid payloads.

The numerical-kernel benchmark generates positive-definite catalogs at 8, 32, and 64 coordinates.  Evidence transitions are compared with batch inversion and dynamic Cholesky.  Catalog parameter and rank-one kernels are compared with canonical rebuild after the target catalog has already been validated.  SQLite validation, logging, and transaction time are deliberately excluded from these two kernel measurements.

\subsection{Conditioning stress}

Orthogonally rotated positive-definite matrices are generated with target condition numbers from $10$ through $10^9$.  A middle coordinate is repeatedly withdrawn and restored for up to 1,000 cycles.  At every checkpoint the explicit-inverse view, factorized comparator, and independent batch solve are compared.  The certificate outcome, inverse residual, statistic residuals, rebuild count, and answer discrepancy are recorded.  The representation boundary is determined by the certificate policy fixed before examining the stress outcomes.

\subsection{Transactional scale}

The SQLite study registers catalogs and commits typed evidence events for increasing numbers of independent units.  It measures committed-event throughput, current-view lookup, fixed-length historical resolution, database size, rollback after invalid events, and restart recovery.  The workload is single-writer.  Historical lookup recompiles one unit's eligible revision prefix and is not presented as a general temporal-index benchmark.

\subsection{Controlled latent measurement}

Controlled populations provide latent truth unavailable in field data.  Customer groups, rather than rows, define outer folds.  Only sampled anchors expose adjudicated latent values during catalog fitting.  The inverse and direct comparator receive the same context, outcome signal, typed documents, and missingness indicators.  Evaluation distinguishes maintenance fidelity from model adequacy: one set of checks asks whether the maintained query equals its batch definition; another compares its latent error with same-anchor predictors and oracle-compatible catalogs.

\subsection{Public-data analogue}

The public-data study streams source events strictly before the first payment decision and derives a fixed pre-decision coordinate representation.  Source-year target ratios remain evaluation-only and are perturbed in a leakage check that requires unchanged fitted states and predictions.  The base stream is naturally append-only.  Correction, withdrawal, and restoration are then injected over the derived pre-decision values solely to exercise lifecycle semantics on heterogeneous public values.  These injected revisions are never described as source events or evidence of a naturally occurring enterprise revision process.

\section{Implementation Map and Scope}

The accompanying code package contains the immutable inverse-view state and transitions, the versioned SQLite resolver and transaction layer, the finite-precision certificate, the dynamic Cholesky comparator, and the controlled study runner.  It deliberately contains no datasets, derived observations, cached models, experiment outputs, or test fixtures.

The prototype does not claim arbitrary valid-time interval queries, multiwriter scheduling, a new general-purpose storage engine, or universal superiority of explicit inverse maintenance.  Its claim is narrower: when the catalog and evidence are jointly resolved at one system-time cutoff, typed transitions and conservative fallback preserve the declared canonical analytic query, subject to an executable numerical policy.